\pdfoutput=1
\documentclass[letterpaper]{article}
\usepackage[preprint]{aaai2027}
\usepackage[hyphens]{url}
\usepackage{graphicx}
\usepackage{natbib}
\usepackage{caption}
\usepackage{amsmath,amssymb}
\usepackage{booktabs}

\newcommand{\hdr}[2]{\textbf{\begin{tabular}{@{}c@{}}#1\\[-1pt]#2\end{tabular}}}
\newcommand{\plat}[2]{\parbox[c]{76pt}{\raggedright\sloppy #1 #2}}

\title{AgMSim: A Simulation Testbed for Agentic Mobility Systems\\ with Human and Machine Agency}
\author{
    Chengbo Zhang,
    Jiyao Wang,
    Yunbiao Wang,
    Jiangbo Yu\corresponding
}
\affiliations{
    Department of Civil Engineering, McGill University, Montreal, QC, Canada\\
    jiangbo.yu@mcgill.ca
}

\begin{document}
\maketitle

\begin{abstract}
Human agency, the capacity to form or interpret goals and pursue them adaptively, has always shaped transportation. Machine agency is emerging as large language model (LLM) agents interpret requests, use tools, consult other agents, and act for others. Existing models generally assume travelers and operators decide for themselves, rather than modeling delegation, text goals, or the distinction between agency and autonomy, the authority to execute decisions without human intervention. Building on formal agentic mobility theory, we introduce the Agentic Mobility Simulator (AgMSim), an extensible four-layer platform for within-day agentic mobility systems. AgMSim separates agent representation and delegation, a deterministic simultaneous-observation kernel with fair decision latency, pluggable physical traffic dynamics with whole-system evaluation, and modular exact offline replay. We verify the non-agentic engine against MATSim 2025.0 and present 24-hour Montreal experiments showing how human and machine agency shape efficiency, cost, equity, emissions, and energy.
\end{abstract}

\section{Introduction}

Mobility decisions are increasingly made \emph{for} people rather than \emph{by} them. LLM agents that plan, call tools, and communicate \citep{Yao2023,Park2023} can handle requests such as reaching a clinic by nine while keeping the trip cheap, then pick routes, signal timings, or tolls on shared roads. Evaluating individual agents in isolation does not fully capture network-level behavior, because travelers share finite capacity and delegated choices interact through congestion, review delays, and collective limits. When many vehicles reroute, seek chargers, or await approval, local choices can shift bottlenecks or raise mileage and energy use.

Studying these interactions requires separating human goals, machine reasoning, execution authority, and physical traffic dynamics. Existing platforms cover distinct parts of this space (Table~\ref{tab:compare}). Established simulators such as MATSim \citep{Horni2016} and SUMO \citep{Lopez2018} focus on traffic flow and route assignment where travelers act on known utilities or rules. Recent LLM extensions support scenario setup in ChatSUMO \citep{Li2024ChatSUMO}, operator dialogue in TrafficGPT \citep{Zhang2024TrafficGPT}, driving \citep{Fu2024LimSim}, and signal control \citep{Lai2025LLMLight}, while others study day-to-day route choice \citep{Wang2025} or generative-agent mobility such as GATSim \citep{Liu2026}. However, prior tools bundle reasoning capability with fixed execution authority, making it hard to separate agent intelligence from human review latency or coordination.

\begin{table}[t]
\centering\small\setlength{\tabcolsep}{0pt}
\begin{tabular*}{\columnwidth}{@{\extracolsep{\fill}}lcccc@{}}
\toprule
\textbf{Platform} & \hdr{Human}{agency} & \hdr{Machine}{agency} & \hdr{Graded}{autonomy} & \textbf{Delegation} \\
\midrule
\plat{MATSim}{\citep{Horni2016}} & $\circ$ & -- & -- & -- \\
\addlinespace[2.5pt]
\plat{SUMO}{\mbox{\citep{Lopez2018}}} & $\circ$ & -- & -- & -- \\
\addlinespace[2.5pt]
\plat{ChatSUMO}{\citep{Li2024ChatSUMO}} & $\checkmark$ & $\checkmark$ & -- & $\circ$ \\
\addlinespace[2.5pt]
\plat{TrafficGPT}{\mbox{\citep{Zhang2024TrafficGPT}}} & $\checkmark$ & $\checkmark$ & $\circ$ & $\circ$ \\
\addlinespace[2.5pt]
\plat{GATSim}{\citep{Liu2026}} & $\checkmark$ & $\checkmark$ & -- & -- \\
\addlinespace[2.5pt]
\textbf{AgMSim (ours)} & $\checkmark$ & $\checkmark$ & $\checkmark$ & $\checkmark$ \\
\bottomrule
\end{tabular*}
\caption{Comparison of agency, autonomy, and delegation in selected mobility simulators. $\checkmark$ explicit, $\circ$ partial (fixed-utility or driver models, chat feedback, or setup and assistant delegation), and -- absent.}
\label{tab:compare}
\end{table}

To address this gap, we introduce the \textbf{Agentic Mobility Simulator (\mbox{AgMSim})}, a platform that independently controls machine agency and autonomy over a unified decision interface and verified physics. This design enables counterfactuals that prior simulators cannot easily run, including sweeping one policy across the full agency-by-autonomy space, varying human review habits in mixed fleets, and comparing rules, solvers, and LLMs under equal thinking latency and exact replay. We (1) operationalize agentic mobility theory \citep{Yu2025,YuEslami2026} into a within-day loop, (2) build AgMSim's modular four-layer architecture (Table~\ref{tab:design}), and (3) verify its non-agentic engine against MATSim 2025.0 before running 24-hour Montreal experiments. Interactive demo at \url{https://hmts-lab.github.io/agenticmobility/}.

\begin{figure*}[t]
\centering
\includegraphics[width=\textwidth]{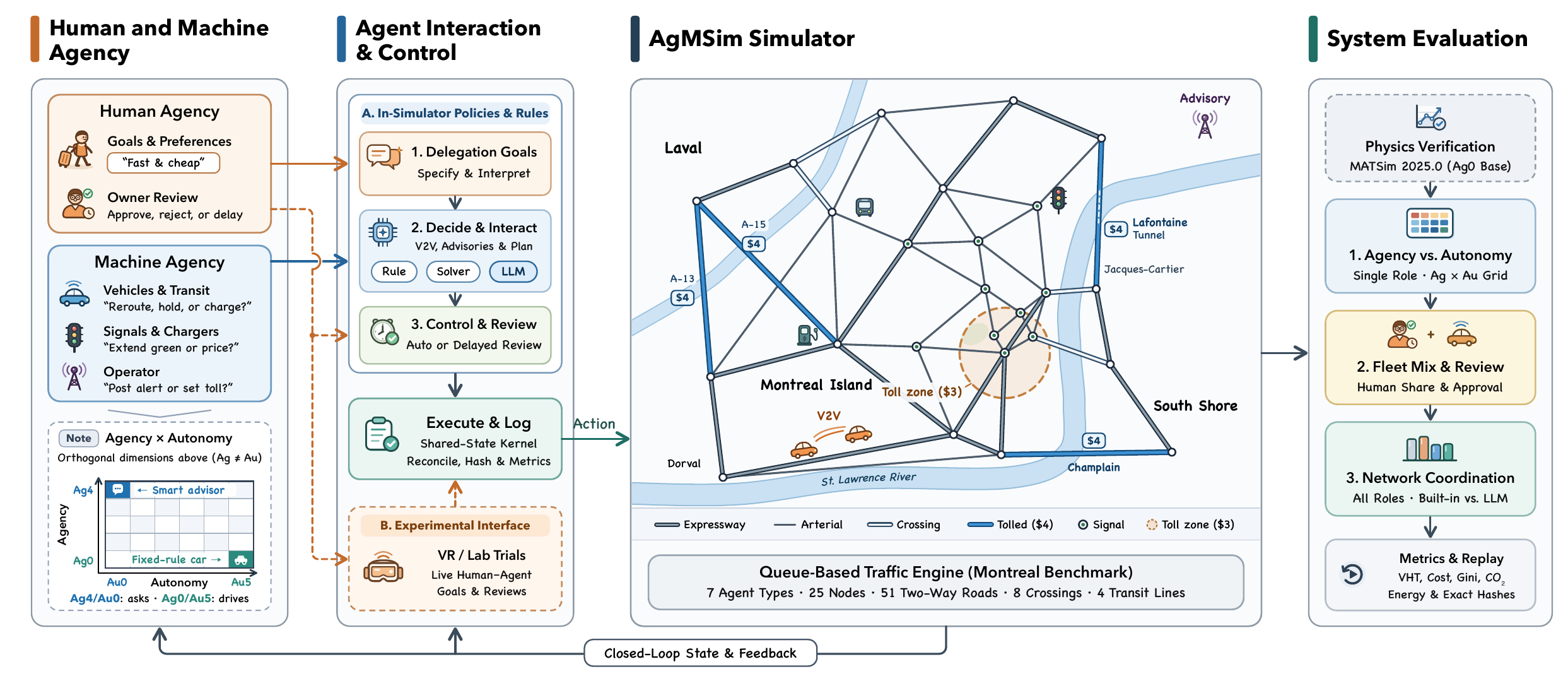}
\caption{Overview of AgMSim and its default 24-hour Montreal benchmark, showing human and machine agency annotated by their agency-by-autonomy space (left), in-simulator policies and external experimental interaction pathways feeding the simulator (center), and progressive evaluation from \mbox{Ag0} verification to network coordination (right).}
\label{fig:arch}
\end{figure*}

\section{Modeling Framework of Human Agency, Machine Agency, and Autonomy}

AgMSim builds on the conceptual and mathematical foundations of agentic mobility systems \citep{Yu2025,YuEtAl2025a,YuEslami2026} (Fig.~\ref{fig:arch}). Deferring formal proofs to \citet{YuEslami2026}, we summarize the core distinctions governing our within-day platform.

\noindent\textbf{Human agency, machine agency, and social orientation.}
Social cognitive theory separates personal agency (acting oneself), proxy agency (having another act on one's behalf), and collective agency (pooling effort) \citep{Bandura2001}, while social orientation spans self-oriented (I-mode) to collective-oriented (we-mode) reasoning \citep{Tuomela2007,YuEslami2026}. Classical travel models assume direct personal agency, whereas economic agency theory notes that delegation separates preference-holders from decision-makers and introduces agency cost \citep{JensenMeckling1976}. Here, \emph{human agency} remains at both ends, as travelers hold true utilities $U_p$, express goals, and review proposals. \emph{Machine agency} extends proxy and collective agency to vehicles, services, and operators. Defined functionally by what a unit interprets, remembers, observes, and communicates, it unifies rules, solvers, and LLMs \citep{Yu2025,YuEslami2026}.

\noindent\textbf{Separating agency from autonomy.}
Following \citet{YuEtAl2025a}, \citet{SAE2021}, and the orthogonality analysis of \citet{YuEslami2026}, \emph{machine agency} (\mbox{Ag0--Ag4}, non-agentic to reflective) captures goal-handling and adaptive capability, whereas \emph{autonomy} (\mbox{Au0--Au5}, advisory to full) is the authority to execute decisions \emph{without human intervention}. Neither implies the other, and higher levels on either dimension need not improve network outcomes \citep{YuEslami2026}. A fixed-rule car (\mbox{Ag0/Au5}) acts alone without adapting goals, while a reflective advisor (\mbox{Ag4/Au0}) interprets requests without executing alone. Review operates as practiced \citep{ParasuramanManzey2010}, since routine approval turns \mbox{Au0} into full autonomy and slow replies expire proposals.

\noindent\textbf{Within-day delegated decision loop.}
Extending day-to-day analysis on stylized routes \citep{YuEslami2026} to within-day link dynamics, AgMSim logs each delegated step on state $s$ in four stages,
\begin{equation}\label{eq:step}
\begin{aligned}
\text{Specify:}   &\quad U_p \;\to\; g, \\
\text{Interpret:} &\quad (g, m, y) \;\to\; \hat{\gamma}, \\
\text{Decide:}    &\quad (\hat{\gamma}, m, y) \;\to\; (d, c), \\
\text{Execute:}   &\quad u =
\begin{cases}
\mathrm{exec}(s, d), & d \in E_i(s), \\
\mathrm{exec}(s, h), & d \notin E_i(s),
\end{cases}
\end{aligned}
\end{equation}
followed by message delivery and traffic transition $s \to s'$. Here $g$ is the stated goal, $\hat{\gamma}$ is the objective interpreted from $g$, memory $m$, and observation $y$, and $(d, c)$ are the proposed action and messages (such as vehicle-to-vehicle [V2V] reports or advisories). The set $E_i(s)$ holds actions allowed without intervention, $h$ records the review outcome (approved, rejected, or expired), and $\mathrm{exec}(\cdot)$ reconciles the action against current state and feasibility filters \citep{YuEslami2026}.

\begin{table*}[t]
\centering\small\setlength{\tabcolsep}{0pt}
\begin{tabular*}{\textwidth}{@{\extracolsep{\fill}}llll@{}}
\toprule
\textbf{Architecture layer} & \textbf{Foundation} & \textbf{Core mechanisms in AgMSim} & \textbf{Capability enabled} \\
\midrule
1. Agent, decision & Agency \citep{YuEslami2026} & Channels, \mbox{Ag0--Ag4}, \mbox{Au0--Au5} & Full agency--autonomy space \\
\addlinespace[1.5pt]
2. Execution kernel & Information \citep{Witsenhausen1971} & 7-phase shared $S_t$, think time & No order bias, fair latency \\
\addlinespace[1.5pt]
3. Traffic, metrics & Kinematic waves \citep{Newell1993} & Pluggable queues, MATSim & Verified flow, metrics \\
\addlinespace[1.5pt]
4. Modular, replay & Goals, drift \citep{HadfieldMenell2017,He2025} & Registries, $\hat{\gamma}$ logs, hashes & Extensible, exact replay \\
\bottomrule
\end{tabular*}
\caption{Four-layer architecture of AgMSim, linking each layer to its foundation, mechanisms, and enabled capability.}
\label{tab:design}
\end{table*}

\noindent\textbf{Requirements for platform design.}
Operationalizing~\eqref{eq:step} imposes three requirements \citep{YuEslami2026}. First, disabling machine agency (\mbox{Ag0}) must recover classical traffic dynamics \citep{Cascetta1989} to verify physics apart from AI policies. Second, disclosing $\hat{\gamma}$ separates misread goals from decision quality \citep{HadfieldMenell2017}. Third, tracking full augmented state (memories, pending reviews, messages) guarantees counterfactual replay. Together, these distinctions organize AgMSim's four layers and our three progressive experiments below.

\section{The AgMSim Platform}

AgMSim implements this framework in four layers (Table~\ref{tab:design}), from agent decisions to traffic flow and replay, with default settings in Appendix Table~\ref{tab:app_bench}.

\noindent\textbf{1. Agent and decision layer.}
Permissions factor across three orthogonal axes. \emph{Channels} set what an agent decides (route, transfer, or charging). \emph{Agency} (\mbox{Ag0--Ag4}) sets goal form (menu, sentence, or exact), objective formation, and messaging. \emph{Autonomy} (\mbox{Au0--Au5}) splits direct execution from delayed human review. Unpermitted choices take defaults without calling the policy, letting one model be tested across the full agency--autonomy space. Following MATSim \citep{Horni2016}, each traveler holds a daily activity chain scored by Charypar-Nagel utility scaled into USD by value of time, while delegated agents edit remaining plans within the day and MATSim XML import stays supported at \mbox{Ag0}. Rules, exact solvers, LLMs, and external services share one contract with structured observations, feasible action sets, and one retry before a counted fallback, enabling external agent frameworks and human-subject interfaces.

\noindent\textbf{2. Deterministic execution kernel.}
To prevent order bias within a tick, AgMSim advances $S_{t+\Delta t} = F(S_t, A_t, \xi_t)$ in seven fixed phases. Exogenous events fire and reports exchange, active agents observe the \emph{same} $S_t$ filtered by their information structure \citep{Witsenhausen1971}, policies run, actions apply in fixed role (operator, chargers, travelers, buses, vehicles) and ID order, interactions settle, physics advances, and events plus a state hash are logged. Triggers are event-driven and independent of $\Delta t$. To avoid freezing the clock or confounding API speed with behavior, each role incurs a fixed simulated thinking time regardless of policy (Table~\ref{tab:app_bench}), while slow calls run concurrently and reconcile against current state on return, dropping if stale.

\begin{table}[b]
\centering\small\setlength{\tabcolsep}{0pt}
\begin{tabular*}{\columnwidth}{@{\extracolsep{\fill}}lrrr@{}}
\toprule
\textbf{Benchmark (Ag0)} & \hdr{MATSim}{time (s)} & \hdr{AgMSim}{time (s)} & \hdr{Error or}{path gap} \\
\midrule
Corridor (1 day) & 1{,}133 & 1{,}133 & 0~s error \\
Montreal (6 days) & 1{,}733--2{,}195 & 1{,}733--2{,}195 & 0~s error \\
\midrule
Day 0 (independent) & 1{,}932$\pm$183 & 1{,}941$\pm$188 & 30.5\% / 30.7\% \\
Day 50 (replanning) & 1{,}384$\pm$120 & 1{,}377$\pm$116 & 3.3\% / 3.1\% \\
\bottomrule
\end{tabular*}
\caption{Verification against MATSim 2025.0 (\mbox{Ag0}, cars only, 1~s queue rules, mean car-leg time). Top rows match release draws. Bottom rows show mean $\pm$ standard deviation (SD), 3 seeds, 50 replanning days, path gap over shortest paths (MATSim~/~AgMSim).}
\label{tab:matsim}
\end{table}

\noindent\textbf{3. Physical traffic and evaluation layer.}
Traffic engines are pluggable, pairing a default link-exit queue model with finite capacity, storage, and backward-wave spillback \citep{Newell1993} with a built-in MATSim-rule engine. Table~\ref{tab:matsim} verifies the MATSim-rule engine at \mbox{Ag0} (cars only) against MATSim 2025.0, matching matched-draw runs with zero arrival error and converging closely over multi-day replanning, while the default queue engine tracks it closely (Table~\ref{tab:app_bench}). Every run logs whole-system metrics across efficiency (trip time, vehicle hours traveled [VHT], speed), cost and equity (generalized cost, value-of-time groups, travel-time Gini), and operations and environment (vehicle kilometers traveled [VKT], distance-based $\mathrm{CO_2}$ proxy, charging energy, empty travel, tolls, and mode share), with optional road-entry filters.

\noindent\textbf{4. Modularity, replay, and workbench.}
Name-based registries let users swap networks, horizons, roles, policies, traffic models, and metrics via configuration files or plugins, avoiding single-city lock-in. For attribution \citep{HadfieldMenell2017}, routing agents disclose interpreted value of time $\hat{\gamma}$ (USD/h), scored by $C_p(r) = \mathrm{toll}(r) + c_{\mathrm{km}}\,d(r) + \frac{v_p}{60}\,\widehat{T}(r)$. Because hosted LLM inference can vary across live runs even at $T{=}0$ \citep{He2025}, AgMSim pairs fixed seeds, common random numbers, recorded replies, and augmented-state hashes for exact offline replay. AgMSim ships with a 24-hour Montreal benchmark with bridges, transit, tolls, and a morning disruption (Fig.~\ref{fig:arch}, Table~\ref{tab:app_bench}), plus a browser workbench for configuring agency and autonomy and inspecting decision states.

\section{Experiments}

To test the three distinctions in our framework progressively, we move from (1) single-role agency--autonomy orthogonality on private cars, to (2) human agency in mixed fleets and owner review ($h$ in~\eqref{eq:step}), to (3) collective multi-role coordination ($c$ across vehicles, services, and the operator) with both built-in and LLM agents. All runs use the 24-hour Montreal benchmark with common random numbers and paired 95\% confidence intervals (CIs) (full values and CIs in Appendix Tables~\ref{tab:app_grid}--\ref{tab:app_roles}).

\begin{figure}[t]
\centering
\includegraphics[width=\columnwidth]{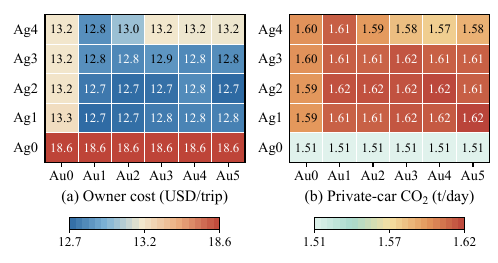}
\caption{24~h \mbox{Ag0--Ag4} by \mbox{Au0--Au5} grid (built-in, 5 seeds), (a) owner cost (USD/trip), (b) private-car $\mathrm{CO_2}$ (t/day).}
\label{fig:grid}
\end{figure}

\noindent\textbf{Experiment 1. Agency-by-autonomy system trade-offs.}
Testing machine-agency and autonomy orthogonality across the full private-car grid (\mbox{Ag0--Ag4} by \mbox{Au0--Au5}, built-in agents, Fig.~\ref{fig:grid}, Table~\ref{tab:app_grid}) reveals opposing metric shifts. Moving from \mbox{Ag0} to \mbox{Ag1--Ag3} at \mbox{Au1--Au5} cuts system VHT by a quarter, lowers owner cost by nearly a third, lifts speed, and narrows travel-time inequality, as adaptive cars divert off queued bottlenecks and tolled crossings onto faster paths. Those detours, however, add daily mileage and raise distance-based private-car $\mathrm{CO_2}$ by about 7\%. Restricting execution to \mbox{Au0} raises owner cost under the identical policy because delayed approvals arrive after cars pass decision junctions, expiring proposals and leaving vehicles on congested or tolled links. Advancing to \mbox{Ag4} at \mbox{Au2--Au5} enables proactive self-charging and transit transfers, shifting marginal car trips to bus and trimming car $\mathrm{CO_2}$, yet sending empty cars to fast chargers, tripling charging energy, creating charger queues, and lengthening door-to-door trips. Confirming \citet{YuEslami2026}, higher agency and autonomy yield multi-metric trade-offs rather than monotonic gains.

\begin{figure}[t]
\centering
\includegraphics[width=\columnwidth]{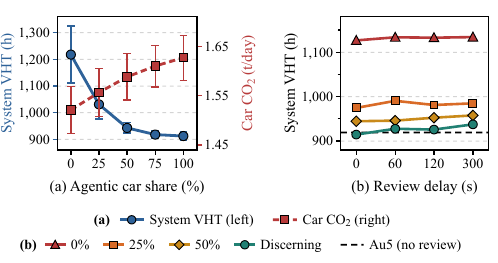}
\caption{24~h human--machine mix (built-in), (a) fleet share (10 seeds, $\pm$ SD), (b) human review at \mbox{Ag2/Au0} (5 seeds).}
\label{fig:mix}
\end{figure}

\noindent\textbf{Experiment 2. Human--machine mix and human review.}
Next, we fix machine capability at \mbox{Ag2} to isolate human agency across fleet adoption and owner review. Mixing \mbox{Ag2/Au5} cars with \mbox{Ag0} human drivers from 0\% to 100\% (Fig.~\ref{fig:mix}a, Table~\ref{tab:app_pen}) cuts VHT monotonically by a quarter while lifting speed, equity, and detour-driven car $\mathrm{CO_2}$. Already at 25\% share, non-adopters gain substantial savings because early-adopting cars pull flow off saturated bottlenecks and curb backward-wave spillback. Once primary queues clear around 50--75\%, further adoption yields diminishing speed gains while detour mileage still accumulates. Fixing the fleet at \mbox{Ag2/Au0} and varying review practice ($h$ in~\eqref{eq:step}, Fig.~\ref{fig:mix}b, Table~\ref{tab:app_rev}) spans most of the gap between full autonomy and non-agentic driving. Instant full approval matches \mbox{Au5} identically, whereas discerning review at low delay preserves near-autonomous efficiency while curbing excess $\mathrm{CO_2}$ by rejecting misread, unprofitable detours. Slow replies expire valid reroutes past junctions and low approval suppresses diversion, showing that human review habits govern effective autonomy.

\noindent\textbf{Experiment 3. Multi-role coordination and LLM agents.}
Finally, scaling from private cars to collective agency across roles ($c$ in~\eqref{eq:step}, Table~\ref{tab:roles}, Table~\ref{tab:app_roles}) tests how shared network information alters outcomes. Local-vision cars alone worsen VHT and cost over human-only baselines because vehicles react belatedly after queues form and herd onto the same secondary roads \citep{BenAkiva1991}. Layering V2V reports, operator advisories, signals, and service agents propagates disruption awareness upstream so reroutes spread early before spillback locks the network, cutting VHT by a third and lowering cost and inequality alongside higher mileage and car $\mathrm{CO_2}$. Assigning DeepSeek Flash (\texttt{deepseek-flash}, $T{=}0$, thinking off, exact replays) to private cars, on-demand cars, and the operator yields comparable coordinated gains (Table~\ref{tab:roles}). Disabling coordination cuts LLM rerouting roughly in half due to missing upstream visibility, trapping vehicles on shorter queued links with higher congestion, cost, and inequality yet lower detour $\mathrm{CO_2}$, confirming that these collective trade-offs persist across built-in and LLM backends.

\begin{table}[!ht]
\centering\small\setlength{\tabcolsep}{0pt}
\begin{tabular*}{\columnwidth}{@{\extracolsep{\fill}}lrrrrr@{}}
\toprule
\textbf{System (24 h)} & \hdr{VHT}{(h)} & \hdr{Speed}{(km/h)} & \hdr{Cost}{(USD)} & \textbf{Gini} & \hdr{Car}{CO$_2$ (t)} \\
\midrule
Human-only (A0)      & 1{,}428 & 25.5 & 21.04 & 0.47 & 1.51 \\
Local cars only (A1) & 1{,}527 & 24.0 & 21.90 & 0.50 & 1.54 \\
Built-in full (A4)   &     960 & 40.7 & 14.51 & 0.32 & 1.66 \\
\midrule
LLM isolated         & 1{,}166 & 31.5 & 18.13 & 0.41 & 1.54 \\
LLM coordinated (M4) &     964 & 41.4 & 15.65 & 0.32 & 1.63 \\
\bottomrule
\end{tabular*}
\caption{24-hour built-in (10 seeds) and DeepSeek Flash LLM (5 seeds) outcomes (all-traveler cost, travel-time Gini, distance-based car $\mathrm{CO_2}$; full ladder and CIs in Table~\ref{tab:app_roles}).}
\label{tab:roles}
\end{table}

\section{Discussion and Conclusion}

We presented AgMSim, an extensible four-layer platform operationalizing formal agentic mobility theory \citep{YuEslami2026} for within-day networks. By independently controlling agency and autonomy over a deterministic concurrent kernel, verified traffic physics, and exact offline replay, AgMSim enables controlled counterfactuals across built-in and LLM policies. Our progressive 24-hour experiments show how bottleneck diversion, review expiry, self-charging queues, and upstream information sharing generate multi-metric trade-offs across efficiency, cost, equity, emissions, and energy.

Current limitations reflect default settings rather than the architecture, including a coarse scaled network, simplified queue dynamics, fixed-cycle signals, an unlearned baseline, distance-based emissions, and LLM runs covering one non-thinking model, five goal templates, and synthetic owners. Through pluggable registries, future work can add microscopic emission and behavioral models, larger multi-day networks, reasoning models across the full agency--autonomy spectrum, and interactive human-in-the-loop experiments.

\bibliography{refs}

\begin{thebibliography}{24}
\providecommand{\natexlab}[1]{#1}

\bibitem[{Bandura(2001)}]{Bandura2001}
Bandura, A. 2001.
\newblock Social cognitive theory: An agentic perspective.
\newblock \emph{Annual Review of Psychology}, 52: 1--26.

\bibitem[{Ben-Akiva, de~Palma, and Kaysi(1991)}]{BenAkiva1991}
Ben-Akiva, M.; de~Palma, A.; and Kaysi, I. 1991.
\newblock Dynamic network models and driver information systems.
\newblock \emph{Transportation Research Part A: General}, 25: 251--266.

\bibitem[{Cascetta(1989)}]{Cascetta1989}
Cascetta, E. 1989.
\newblock A stochastic process approach to the analysis of temporal dynamics in transportation networks.
\newblock \emph{Transportation Research Part B: Methodological}, 23: 1--17.

\bibitem[{Fu et~al.(2024)Fu, Lei, Wen, Cai, Mao, Dou, Shi, and Qiao}]{Fu2024LimSim}
Fu, D.; Lei, W.; Wen, L.; Cai, P.; Mao, S.; Dou, M.; Shi, B.; and Qiao, Y. 2024.
\newblock {LimSim++}: A closed-loop platform for deploying multimodal {LLMs} in autonomous driving.
\newblock In \emph{IEEE Intelligent Vehicles Symposium (IV)}, 1084--1090.

\bibitem[{Hadfield-Menell et~al.(2017)Hadfield-Menell, Milli, Abbeel, Russell, and Dragan}]{HadfieldMenell2017}
Hadfield-Menell, D.; Milli, S.; Abbeel, P.; Russell, S.~J.; and Dragan, A. 2017.
\newblock Inverse reward design.
\newblock In \emph{Advances in Neural Information Processing Systems (NeurIPS)}.

\bibitem[{He(2025)}]{He2025}
He, H. 2025.
\newblock Defeating nondeterminism in {LLM} inference.
\newblock Thinking Machines Lab: Connectionism (blog).

\bibitem[{Horni, Nagel, and Axhausen(2016)}]{Horni2016}
Horni, A.; Nagel, K.; and Axhausen, K.~W., eds. 2016.
\newblock \emph{The Multi-Agent Transport Simulation {MATSim}}.
\newblock London: Ubiquity Press.

\bibitem[{Jensen and Meckling(1976)}]{JensenMeckling1976}
Jensen, M.~C.; and Meckling, W.~H. 1976.
\newblock Theory of the firm: Managerial behavior, agency costs and ownership structure.
\newblock \emph{Journal of Financial Economics}, 3: 305--360.

\bibitem[{Lai et~al.(2025)Lai, Xu, Zhang, Liu, and Xiong}]{Lai2025LLMLight}
Lai, S.; Xu, Z.; Zhang, W.; Liu, H.; and Xiong, H. 2025.
\newblock {LLMLight}: Large language models as traffic signal control agents.
\newblock In \emph{Proceedings of the ACM SIGKDD Conference on Knowledge Discovery and Data Mining (KDD)}.

\bibitem[{Li, Azfar, and Ke(2024)}]{Li2024ChatSUMO}
Li, S.; Azfar, T.; and Ke, R. 2024.
\newblock {ChatSUMO}: Large language model for automating traffic scenario generation in simulation of urban mobility.
\newblock \emph{IEEE Transactions on Intelligent Vehicles}, 10: 4962--4973.

\bibitem[{Liu, Li, and Ma(2026)}]{Liu2026}
Liu, Q.; Li, C.; and Ma, W. 2026.
\newblock {GATSim}: Urban mobility simulation with generative agents.
\newblock \emph{Transportation Research Part C: Emerging Technologies}, 186: 105576.

\bibitem[{Lopez et~al.(2018)Lopez, Behrisch, Bieker-Walz, Erdmann, Fl{\"o}tter{\"o}d, Hilbrich, L{\"u}cken, Rummel, Wagner, and Wie{\ss}ner}]{Lopez2018}
Lopez, P.~A.; Behrisch, M.; Bieker-Walz, L.; Erdmann, J.; Fl{\"o}tter{\"o}d, Y.-P.; Hilbrich, R.; L{\"u}cken, L.; Rummel, J.; Wagner, P.; and Wie{\ss}ner, E. 2018.
\newblock Microscopic traffic simulation using {SUMO}.
\newblock In \emph{IEEE International Conference on Intelligent Transportation Systems (ITSC)}, 2575--2582.

\bibitem[{Newell(1993)}]{Newell1993}
Newell, G.~F. 1993.
\newblock A simplified theory of kinematic waves in highway traffic, part {I}: General theory.
\newblock \emph{Transportation Research Part B: Methodological}, 27: 281--287.

\bibitem[{Parasuraman and Manzey(2010)}]{ParasuramanManzey2010}
Parasuraman, R.; and Manzey, D.~H. 2010.
\newblock Complacency and bias in human use of automation: An attentional integration.
\newblock \emph{Human Factors}, 52: 381--410.

\bibitem[{Park et~al.(2023)Park, O'Brien, Cai, Morris, Liang, and Bernstein}]{Park2023}
Park, J.~S.; O'Brien, J.~C.; Cai, C.~J.; Morris, M.~R.; Liang, P.; and Bernstein, M.~S. 2023.
\newblock Generative agents: Interactive simulacra of human behavior.
\newblock In \emph{Proceedings of the 36th Annual ACM Symposium on User Interface Software and Technology (UIST)}.

\bibitem[{{SAE International}(2021)}]{SAE2021}
{SAE International}. 2021.
\newblock Taxonomy and definitions for terms related to driving automation systems for on-road motor vehicles.
\newblock Standard J3016\_202104.

\bibitem[{Tuomela(2007)}]{Tuomela2007}
Tuomela, R. 2007.
\newblock \emph{The Philosophy of Sociality: The Shared Point of View}.
\newblock Oxford: Oxford University Press.

\bibitem[{Wang et~al.(2025)Wang, Duan, He, Lyu, Chen, Zheng, Yao, and Ma}]{Wang2025}
Wang, L.; Duan, P.; He, Z.; Lyu, C.; Chen, X.; Zheng, N.; Yao, L.; and Ma, Z. 2025.
\newblock Agentic large language models for day-to-day route choices.
\newblock \emph{Transportation Research Part C: Emerging Technologies}, 180: 105307.

\bibitem[{Witsenhausen(1971)}]{Witsenhausen1971}
Witsenhausen, H.~S. 1971.
\newblock On information structures, feedback and causality.
\newblock \emph{SIAM Journal on Control}, 9: 149--160.

\bibitem[{Yao et~al.(2023)Yao, Zhao, Yu, Du, Shafran, Narasimhan, and Cao}]{Yao2023}
Yao, S.; Zhao, J.; Yu, D.; Du, N.; Shafran, I.; Narasimhan, K.; and Cao, Y. 2023.
\newblock {ReAct}: Synergizing reasoning and acting in language models.
\newblock In \emph{International Conference on Learning Representations (ICLR)}.

\bibitem[{Yu(2025)}]{Yu2025}
Yu, J. 2025.
\newblock Preparing for an agentic era of human-machine transportation systems: Opportunities, challenges, and policy recommendations.
\newblock \emph{Transport Policy}, 171: 78--97.

\bibitem[{Yu and Eslami(2026)}]{YuEslami2026}
Yu, J.; and Eslami, A. 2026.
\newblock Mathematical foundations of agentic mobility systems: Human and machine agency across autonomy levels and social orientation.
\newblock Preprint, Department of Civil Engineering, McGill University.

\bibitem[{Yu et~al.(2025)Yu, Frank, Miranda-Moreno, Jafarnejad, Manzolli, Liu, Wang, and Eslami}]{YuEtAl2025a}
Yu, J.; Frank, R.; Miranda-Moreno, L.; Jafarnejad, S.; Manzolli, J.~A.; Liu, F.; Wang, J.; and Eslami, A. 2025.
\newblock Agentic vehicles for human-centered mobility: Definition, prospects, and synergistic co-development with vehicle autonomy.
\newblock arXiv:2507.04996.

\bibitem[{Zhang et~al.(2024)Zhang, Fu, Liang, Zhang, Yu, Cai, and Yao}]{Zhang2024TrafficGPT}
Zhang, S.; Fu, D.; Liang, W.; Zhang, Z.; Yu, B.; Cai, P.; and Yao, B. 2024.
\newblock {TrafficGPT}: Viewing, processing and interacting with traffic foundation models.
\newblock \emph{Transport Policy}, 150: 95--105.

\end{thebibliography}

\appendix
\setcounter{table}{0}
\renewcommand{\thetable}{A\arabic{table}}

\section{Appendix}

\subsection{A. Default Benchmark and Platform Settings}

Table~\ref{tab:app_bench} collects the default 24-hour Montreal benchmark, timing, traffic, and replay parameters referenced in Section~3. Every network, demand profile, policy backend, traffic model, and metric evaluator is registered by name and can be replaced through configuration files or plugins without modifying the deterministic execution kernel.

\subsection{B. Experimental Protocol and Full 24-Hour Results}

Tables~\ref{tab:app_grid}--\ref{tab:app_roles} report complete 24-hour multi-metric means and two-sided paired 95\% confidence intervals across matched seeds (common random numbers) for Experiments 1--3. An asterisk ($^*$) indicates that the paired 95\% CI excludes zero. Effective autonomy measures the fraction of proposed vehicle route or plan changes executed on time (either directly under $E_i(s)$ or after timely owner approval before expiry). All private-car $\mathrm{CO_2}$ totals use the distance-based accounting proxy in Table~\ref{tab:app_bench}. For LLM runs, DeepSeek Flash (\texttt{deepseek-flash}, $T{=}0$, thinking off) governs private cars, on-demand cars, and the network operator across 5 seeds with zero invalid actions after one retry and bit-exact offline replay.

\begin{table*}[t]
\centering\small\setlength{\tabcolsep}{0pt}
\begin{tabular*}{\textwidth}{@{\extracolsep{\fill}}lp{0.73\textwidth}@{}}
\toprule
\textbf{Component} & \textbf{Default 24-hour Montreal benchmark and platform settings} \\
\midrule
Network and horizon & 24~h weekday (00:00--24:00) on a 21 by 17~km simplified Montreal graph with 25 nodes and 51 two-way roads (28 arterials, 15 expressways, 8 river crossings), 1-to-250 platoon scaling (\texttt{capacity\_scale}~$=$~0.004), and 900~s stuck threshold. \\
\addlinespace[1.5pt]
Demand and utility & 900 travelers (70\% car owners, roughly 1{,}825 daily trips) generated from five activity-chain templates (commute, school, errand, leisure, medical); Charypar-Nagel scoring scaled into USD by log-normal value of time (median 20~USD/h, $\sigma{=}0.5$); 0.20~USD/km private-car operating cost. \\
\addlinespace[1.5pt]
Machine roles and latency & Six default machine roles (private electric cars with 60~kWh battery and 0.18~kWh/km draw, 4 transit lines with 25 buses of 120 capacity, 12 on-demand cars at 3.0~USD base plus 1.50~USD/km, 10 inner-city signals with 40~s green, 7 charging stations with 17 ports at 100~kW, and 1 network operator with 300~s review cycle). Fixed thinking latency holds across rules, solvers, and LLMs (30~s cars, 60~s chargers and operator, 120~s travelers). \\
\addlinespace[1.5pt]
Pricing and disruption & 3~USD downtown toll zone (2~km radius around downtown), four 4~USD tolled crossings (Champlain Bridge, Lafontaine Tunnel, A-15, and A-13), and a 40-minute Decarie expressway disruption (07:30--08:10, reducing link speed and capacity to 30\%). \\
\addlinespace[1.5pt]
Traffic and verification & Pluggable 2~s backward-wave link-exit queue engine (default) and 1~s MATSim-rule engine. On 24~h cars-only \mbox{Ag0} runs (3 seeds), the 2~s engine tracks the 1~s MATSim-rule engine closely (per-leg correlation $r{=}0.96$--$0.97$, 13--17\% longer mean travel times). \\
\addlinespace[1.5pt]
Emissions and replay & Distance-based $\mathrm{CO_2}$ proxy (120~g/km private car, 800~g/km bus). Exact offline replay uses fixed seeds, common random numbers, recorded LLM replies (avoiding live $T{=}0$ drift of 0.11~USD/trip observed across three live recordings of seed~1), and augmented-state hashes. \\
\bottomrule
\end{tabular*}
\caption{Default 24-hour Montreal benchmark, timing, traffic, and replay parameters in AgMSim.}
\label{tab:app_bench}
\end{table*}

\begin{table*}[t]
\centering\small\setlength{\tabcolsep}{0pt}
\begin{tabular*}{\textwidth}{@{\extracolsep{\fill}}lrrrrrrrrrr@{}}
\toprule
\textbf{Regime (built-in)} & \hdr{VHT}{(h)} & \hdr{Speed}{(km/h)} & \hdr{Owner}{time (s)} & \hdr{Owner}{cost (USD)} & \textbf{Gini} & \hdr{VKT}{(km)} & \hdr{Car}{CO$_2$ (t)} & \hdr{Empty}{(\%)} & \hdr{Charge}{(kWh)} & \hdr{Car / Bus}{(\%)} \\
\midrule
Ag0 (Au0--Au5) & 1{,}235.4 & 29.43 & 2{,}329 & 18.65 & 0.429 & 36{,}169 & 1.510 & 0.00 & 800 & 67.3 / 30.1 \\
Ag1 / Au0      &   930.6 & 39.61 & 1{,}502 & 13.28 & 0.311 & 36{,}862 & 1.594 & 0.00 & 849 & 67.3 / 30.2 \\
Ag1 / Au5      &   920.8 & 40.30 & 1{,}468 & 12.77 & 0.311 & 37{,}105 & 1.622 & 0.00 & 850 & 67.3 / 30.0 \\
Ag2 / Au5      &   915.1 & 40.45 & 1{,}460 & 12.69 & 0.311 & 37{,}011 & 1.614 & 0.00 & 860 & 67.2 / 30.2 \\
Ag3 / Au0      &   930.6 & 39.63 & 1{,}498 & 13.24 & 0.311 & 36{,}880 & 1.596 & 0.00 & 855 & 67.3 / 30.1 \\
Ag3 / Au5      &   923.3 & 40.10 & 1{,}479 & 12.82 & 0.313 & 37{,}021 & 1.613 & 0.00 & 844 & 67.3 / 30.1 \\
Ag4 / Au2      &   922.7 & 39.98 & 1{,}514 & 13.03 & 0.314 & 36{,}881 & 1.594 & 1.22 & 2{,}526 & 65.8 / 31.5 \\
Ag4 / Au5      &   919.0 & 40.06 & 1{,}544 & 13.22 & 0.316 & 36{,}813 & 1.585 & 2.84 & 2{,}945 & 63.9 / 33.3 \\
\midrule
$\Delta$(Ag3/Au5 $-$ Ag0) & $-312.1^*$ & $+10.67^*$ & $-850^*$ & $-5.83^*$ & $-0.116^*$ & $+852^*$ & $+0.103^*$ & 0.00 & $+44$ & 0.0 / 0.0 \\
$\Delta$(Ag3/Au0 $-$ Ag3/Au5) & $+7.3$ & $-0.47$ & $+19$ & $+0.42^*$ & $-0.002$ & $-140$ & $-0.017$ & 0.00 & $+11$ & 0.0 / 0.0 \\
$\Delta$(Ag4/Au5 $-$ Ag3/Au5) & $-4.2$ & $-0.04$ & $+65^*$ & $+0.40^*$ & $+0.003$ & $-207^*$ & $-0.028^*$ & $+2.84^*$ & $+2{,}101^*$ & $-3.4$ / $+3.2$ \\
\bottomrule
\end{tabular*}
\caption{Experiment 1 representative 24-hour regimes from the \mbox{Ag0--Ag4} by \mbox{Au0--Au5} grid (5 seeds, built-in cars). At \mbox{Au0} (120~s review delay), effective autonomy is 0.48--0.63 across \mbox{Ag1--Ag4}. Paired 95\% CIs are VHT $-312.1{\pm}111.4$~h, owner cost $-5.83{\pm}1.70$~USD, and car $\mathrm{CO_2}$ $+0.103{\pm}0.016$~t (\mbox{Ag3/Au5} vs. \mbox{Ag0}); owner cost $+0.42{\pm}0.34$~USD (\mbox{Ag3/Au0} vs. \mbox{Ag3/Au5}); and owner cost $+0.40{\pm}0.25$~USD, car $\mathrm{CO_2}$ $-0.028{\pm}0.023$~t, and charging $+2{,}101{\pm}294$~kWh (\mbox{Ag4/Au5} vs. \mbox{Ag3/Au5}).}
\label{tab:app_grid}
\end{table*}

\begin{table*}[t]
\centering\small\setlength{\tabcolsep}{0pt}
\begin{tabular*}{\textwidth}{@{\extracolsep{\fill}}lrrrrrrr@{}}
\toprule
\textbf{Agentic car share (Ag2/Au5)} & \hdr{VHT}{(h)} & \hdr{Speed}{(km/h)} & \hdr{Owner cost}{(USD)} & \hdr{Early q1}{(USD)} & \hdr{Late q4}{(USD)} & \textbf{Gini} & \hdr{Car}{CO$_2$ (t)} \\
\midrule
0\% (all Ag0 drivers) & 1{,}218.0 & 29.99 & 18.00 & 17.82 & 18.08 & 0.424 & 1.521 \\
25\%                  & 1{,}031.1 & 35.55 & 14.91 & 12.80 & 15.76 & 0.361 & 1.556 \\
50\%                  &   943.2 & 39.05 & 13.27 & 12.61 & 13.99 & 0.320 & 1.588 \\
75\%                  &   917.5 & 40.33 & 12.71 & 12.49 & 13.23 & 0.311 & 1.610 \\
100\%                 &   912.7 & 40.69 & 12.53 & 12.41 & 12.67 & 0.309 & 1.627 \\
\midrule
$\Delta$(25\% $-$ 0\%)  & $-186.9^*$ & $+5.56^*$ & $-3.09^*$ & $-5.02^*$ & $-2.31^*$ & $-0.063^*$ & $+0.035^*$ \\
$\Delta$(100\% $-$ 0\%) & $-305.4^*$ & $+10.70^*$ & $-5.46^*$ & $-5.41^*$ & $-5.40^*$ & $-0.115^*$ & $+0.106^*$ \\
\bottomrule
\end{tabular*}
\caption{Experiment 2a 24-hour mixed human--machine fleet penetration (10 seeds, built-in \mbox{Ag2/Au5} vs. \mbox{Ag0}). Early adopters (\texttt{q1}) adopt at 25\% share; late adopters (\texttt{q4}) remain non-agentic until 100\% share. Paired 95\% CIs are VHT $-186.9{\pm}53.5$~h, early \texttt{q1} $-5.02{\pm}1.57$~USD, late \texttt{q4} $-2.31{\pm}0.80$~USD, and car $\mathrm{CO_2}$ $+0.035{\pm}0.008$~t (25\% vs. 0\%); and VHT $-305.4{\pm}69.0$~h, speed $+10.70{\pm}1.78$~km/h, owner cost $-5.46{\pm}1.10$~USD, Gini $-0.115{\pm}0.019$, and car $\mathrm{CO_2}$ $+0.106{\pm}0.015$~t (100\% vs. 0\%).}
\label{tab:app_pen}
\end{table*}

\begin{table*}[t]
\centering\small\setlength{\tabcolsep}{0pt}
\begin{tabular*}{\textwidth}{@{\extracolsep{\fill}}lrrrrrr@{}}
\toprule
\textbf{Human review policy and delay (Ag2/Au0)} & \hdr{VHT}{(h)} & \hdr{Speed}{(km/h)} & \hdr{Owner cost}{(USD)} & \textbf{Gini} & \hdr{Car}{CO$_2$ (t)} & \hdr{Effective}{autonomy} \\
\midrule
No review baseline (Au5) & 919.2 & 40.41 & 12.75 & 0.310 & 1.626 & 1.00 \\
100\% approval, 0~s      & 919.2 & 40.41 & 12.75 & 0.310 & 1.626 & 1.00 \\
100\% approval, 300~s    & 936.4 & 39.36 & 13.43 & 0.312 & 1.593 & 0.49 \\
Discerning owner, 0~s    & 914.5 & 40.44 & 12.67 & 0.310 & 1.607 & 0.84 \\
Discerning owner, 120~s  & 925.9 & 39.78 & 13.15 & 0.311 & 1.590 & 0.55 \\
Discerning owner, 300~s  & 937.9 & 39.27 & 13.44 & 0.314 & 1.589 & 0.42 \\
50\% approval, 120~s     & 952.7 & 38.64 & 13.78 & 0.318 & 1.586 & 0.22 \\
25\% approval, 120~s     & 981.3 & 37.40 & 14.36 & 0.332 & 1.574 & 0.08 \\
0\% approval, 120~s      & 1{,}132.5 & 32.13 & 17.37 & 0.405 & 1.523 & 0.00 \\
0\% approval, 300~s      & 1{,}134.0 & 32.09 & 17.41 & 0.406 & 1.523 & 0.00 \\
\midrule
$\Delta$(100\% at 300~s $-$ Au5)      & $+17.2{\pm}9.3^*$ & $-1.05^*$ & $+0.68{\pm}0.22^*$ & $+0.002$ & $-0.033{\pm}0.013^*$ & $-0.51^*$ \\
$\Delta$(Discerning at 0~s $-$ Au5)   & $-4.6{\pm}11.5$   & $+0.03$   & $-0.07{\pm}0.23$   & $0.000$  & $-0.019{\pm}0.009^*$ & $-0.16^*$ \\
$\Delta$(Discerning at 300~s $-$ Au5) & $+18.7{\pm}16.0^*$ & $-1.14^*$ & $+0.70{\pm}0.37^*$ & $+0.004$ & $-0.037{\pm}0.003^*$ & $-0.58^*$ \\
$\Delta$(0\% at 120~s $-$ Au5)        & $+213.3{\pm}83.0^*$ & $-8.28^*$ & $+4.62{\pm}1.29^*$ & $+0.095^*$ & $-0.104{\pm}0.019^*$ & $-1.00^*$ \\
\bottomrule
\end{tabular*}
\caption{Experiment 2b 24-hour human review behavior and response latency at \mbox{Ag2/Au0} (5 seeds, built-in cars, 30\% synthetic goal-reading noise). Instant 100\% approval matches \mbox{Au5} with 0.000 difference across all metrics.}
\label{tab:app_rev}
\end{table*}

\begin{table*}[t]
\centering\small\setlength{\tabcolsep}{0pt}
\begin{tabular*}{\textwidth}{@{\extracolsep{\fill}}lrrrrrrr@{}}
\toprule
\textbf{Multi-role configuration (24 h)} & \hdr{VHT}{(h)} & \hdr{Speed}{(km/h)} & \hdr{All cost}{(USD)} & \hdr{Owner cost}{(USD)} & \textbf{Gini} & \hdr{VKT}{(km)} & \hdr{Car}{CO$_2$ (t)} \\
\midrule
Built-in A0 (human-only)              & 1{,}427.5 & 25.51 & 21.04 & 21.19 & 0.473 & 36{,}225 & 1.512 \\
Built-in A1 (+ local cars, 900~m)     & 1{,}526.7 & 24.02 & 21.90 & 22.39 & 0.501 & 36{,}455 & 1.539 \\
Built-in A2 (+ V2V reports)           &   963.0 & 39.02 & 15.51 & 13.48 & 0.317 & 37{,}562 & 1.671 \\
Built-in A3 (+ operator and signals)  &   958.3 & 39.12 & 14.53 & 12.05 & 0.317 & 37{,}473 & 1.660 \\
Built-in A4 (+ transit, ride, EVCS)   &   959.8 & 40.72 & 14.51 & 11.99 & 0.317 & 39{,}056 & 1.657 \\
Built-in A5 (full + owner review)     &   962.8 & 40.62 & 14.67 & 12.25 & 0.318 & 39{,}092 & 1.662 \\
\midrule
LLM M0 (exact-reference coordinated)  &   963.8 & 41.45 & 15.34 & 12.96 & 0.316 & 39{,}943 & 1.625 \\
LLM M4 (full coordinated system)      &   963.9 & 41.43 & 15.65 & 13.40 & 0.318 & 39{,}923 & 1.628 \\
LLM M4 (without V2V reports)          &   981.5 & 40.97 & 15.90 & 13.76 & 0.323 & 40{,}186 & 1.635 \\
LLM M4 (without operator control)     &   982.1 & 40.81 & 15.71 & 13.61 & 0.319 & 40{,}068 & 1.628 \\
LLM isolated (coordination off)       & 1{,}166.3 & 31.53 & 18.13 & 17.06 & 0.407 & 36{,}503 & 1.544 \\
\midrule
$\Delta$(Built-in A1 $-$ A0) & $+99.2^*$  & $-1.49^*$ & $+0.86^*$ & $+1.20^*$ & $+0.028^*$ & $+230$ & $+0.026^*$ \\
$\Delta$(Built-in A4 $-$ A0) & $-467.8^*$ & $+15.21^*$ & $-6.53^*$ & $-9.20^*$ & $-0.156^*$ & $+2{,}831^*$ & $+0.145^*$ \\
$\Delta$(LLM isolated $-$ M4) & $+202.4^*$ & $-9.90^*$ & $+2.47^*$ & $+3.66^*$ & $+0.089^*$ & $-3{,}420^*$ & $-0.084^*$ \\
\bottomrule
\end{tabular*}
\caption{Experiment 3 24-hour multi-role built-in ladder (10 seeds) and DeepSeek Flash LLM runs (5 seeds, 201{,}860 replayed LLM replies across the 11-arm suite, zero invalid after retry, exact replay). Key paired 95\% CIs are VHT $+99.2{\pm}33.0$~h and all-traveler cost $+0.86{\pm}0.41$~USD (\mbox{A1} vs. \mbox{A0}); VHT $-467.8{\pm}61.2$~h, cost $-6.53{\pm}0.78$~USD, and car $\mathrm{CO_2}$ $+0.145{\pm}0.023$~t (\mbox{A4} vs. \mbox{A0}); and VHT $+202.4{\pm}122.1$~h, speed $-9.90{\pm}2.85$~km/h, cost $+2.47{\pm}1.57$~USD, Gini $+0.089{\pm}0.042$, and car $\mathrm{CO_2}$ $-0.084{\pm}0.027$~t (LLM isolated vs. \mbox{M4}).}
\label{tab:app_roles}
\end{table*}

\end{document}